\documentclass[aps,prb,reprint,longbibliography,superscriptaddress,amsmath,amssymb,floatfix]{revtex4-2}
\usepackage{amsmath,amssymb,bm,graphicx,booktabs}
\usepackage{soul}
\usepackage[T1]{fontenc}
\usepackage{xcolor}
\usepackage[
    colorlinks=true,
    citecolor=blue,
    linkcolor=blue,
    urlcolor=blue
]{hyperref}
\newcommand{\muv}{\mu\mathrm{A}\,\mathrm{V}^{-2}}
\newcommand{\injunit}{10^{9}\mathrm{A}\,\mathrm{V}^{-2}\,\mathrm{s}^{-1}}
\newcommand{\kb}{\bm{k}}

\begin{document}
\title{Doping-controlled bulk photovoltaic effect in noncentrosymmetric two-dimensional semiconductors}
\author{Xixiang Zhang}
\affiliation{College of Physics, Jilin University, Changchun 130012, China}
\affiliation{Suzhou Laboratory, Suzhou 215021, China}
\author{Fu Li}
\email{fu.li@tu-darmstadt.de}
\affiliation{Institute of Materials Science, Technical University of Darmstadt, 64287 Darmstadt, Germany}
\author{Shengqiao Wang}
\affiliation{College of Materials Science and Engineering, Jilin University, Changchun 130012, China}
\author{Harish K. Singh}
\affiliation{Department of Chemistry and Physics of Materials,
University of Salzburg, Jakob-Haringer-Strasse 2a, 5020 Salzburg, Austria}
\author{Yuhao Fu}
\affiliation{College of Physics, Jilin University, Changchun 130012, China}
\author{Hongbin Zhang}
\affiliation{Institute of Materials Science, Technical University of Darmstadt, 64287 Darmstadt, Germany}
\author{Chen Shen}
\email{shenc@szlab.ac.cn}
\affiliation{Suzhou Laboratory, Suzhou 215021, China}
\author{Lijun Zhang}
\affiliation{College of Materials Science and Engineering, Jilin University, Changchun 130012, China}
\begin{abstract}

Chemical substitution provides a promising route to engineer nonlinear
photocurrents in noncentrosymmetric materials, yet its influence on the distinct microscopic mechanisms governing shift and injection currents remains insufficiently understood. Here, we systematically investigate the bulk photovoltaic responses of two-dimensional Cu$_{2-x}$Ag$_x$Bi$_2$S$_4$ using first-principles calculations.
We demonstrate that isovalent Ag substitution substantially modifies
both shift and circular injection currents, accompanied by pronounced
redshifts of their spectral peaks. At $x=0.4$, the shift current
conductivity reaches $778.3~\mu\mathrm{A}/\mathrm{V}^2$ at
$0.17~\mathrm{eV}$, representing an $86.4\%$ enhancement over the
pristine monolayer, while the injection current
increases by $33.1\%$ to $60.1 \times 10^9~\mathrm{A}\,\mathrm{V}^{-2}\,\mathrm{s}^{-1}$.
Momentum-resolved analyses reveal that both enhancements originate
predominantly from strengthened positive contributions near the
Brillouin-zone center. Orbital-projected electronic structures and optical-transition analyses reveal a redistribution
of low-energy interband transitions upon Ag substitution, providing microscopic insight into the distinct evolution of the two photocurrent mechanisms. Our findings establish isovalent alloying as a promising
strategy for tailoring nonlinear photocurrent responses in two-dimensional noncentrosymmetric semiconductors.

\end{abstract}
\maketitle

\section{Introduction}

 The generation and control of photocurrents in quantum materials have attracted considerable attention owing to their potential applications in photodetection and photovoltaic energy conversion~\cite{xia2009ultrafast,cook2017design,ma2017direct,wei2026shift,feng2025high,LiuExciton2026}. In particular, the bulk photovoltaic effect (BPVE) enables the generation of a direct photocurrent in noncentrosymmetric materials without relying on built-in electric fields or conventional $p$-$n$ junctions~\cite{Young2012,cook2017design}. As a second-order nonlinear optical response, the BPVE encompasses distinct photocurrent mechanisms, notably the shift and injection currents, which originate from fundamentally different microscopic processes ~\cite{dai2023recent,zhao2026recent}. The shift current arises from the real-space displacement of electronic charge during interband optical transitions, with its magnitude determined by the optical transition matrix elements and the associated shift vector~\cite{Sipe2000,Fregoso2017}. In contrast, the injection current originates from helicity-dependent interband excitation, leading to an asymmetric carrier population in momentum space. Its magnitude is governed by the circular optical transition matrix elements and the group-velocity differences between the initial and final electronic states~\cite{wang2024manipulating,wang2019ferroicity,de2017quantized}. Understanding how these factors can be simultaneously manipulated is therefore important for developing effective strategies to enhance and control nonlinear photocurrents.

Various strategies, including strain engineering, external electric fields, layer stacking, ferroelectric polarization control, pressure, and chemical substitution, have been explored to tailor nonlinear photocurrent responses in a wide range of noncentrosymmetric materials~\cite{wang2015first,tu2025giant,grinberg2013perovskite,GeSStrain2020,ChenWSSe2023,ValleyField2024,CIPSSwitch2024,PdTeStack2025,BandMix2024,GeTeSnSe2026, wang2026strain,yang2026symmetry,LinPressureInSe2026}. Among these approaches, chemical substitution offers a versatile means of tuning electronic structure, orbital hybridization, and interband optical transitions \cite{shan1999band,hoffmann1987chemistry}. For instance, Bi substitution in $\alpha$-In$_2$Se$_3$ has been shown to introduce Bi-$p$ states into the conduction bands, leading to an enhanced shift-current response in the visible spectral range~\cite{Tiwari2020}. Similarly, chalcogen substitution has been investigated as an effective means of tuning the BPVE in CuInP$_2$S$_6$~\cite{CIPSSwitch2024}. More recently, combined experimental and theoretical investigations have demonstrated an enhanced BPVE in Cd-doped InSe, where the pronounced shift-current response is associated with interband optical transitions involving Cd-modified valence states~\cite{zhou2026cd}. These studies demonstrate the potential of chemical substitution for engineering nonlinear photocurrents. However, how isovalent substitution affects the distinct microscopic mechanisms of shift and circular injection currents remains largely unexplored.

Here, we use first-principles calculations to investigate how isovalent Ag substitution tunes the shift and circular injection currents in noncentrosymmetric Cu$_{2-x}$Ag$_x$Bi$_2$S$_4$ monolayers. As the Ag content increases, the band gap narrows steadily, whereas the peak magnitudes of both photocurrents are largest at the intermediate composition $x=0.4$ among the compositions studied. To elucidate the origin of these enhancements, we compare the pristine and $x=0.4$ monolayers using orbital-projected band structures, optical transition matrix elements, and momentum-resolved photocurrents. Momentum-resolved analyses reveal that both responses are dominated by contributions near the $\Gamma$ point, with their enhancements arising from distinct microscopic factors involving optical transition strengths, shift displacements, and interband velocity differences. The nonmonotonic photocurrent trends underscore the need to examine the underlying interband transitions when assessing the effect of substitution on photocurrent strength.

\section{METHODS}

Within the electric-dipole approximation, we consider the
intrinsic second-order shift and circular injection contributions
to the dc photocurrent density~\cite{CeAlSi2025}:
\begin{equation}
\langle \mathbf{J}_{\mathrm{DC}}\rangle^{(2)}
= \langle \mathbf{J}_{\mathrm{SC}}\rangle^{(2)}
+ \langle \mathbf{J}_{\mathrm{IC}}\rangle^{(2)},
\end{equation}
where
\begin{align*}
\langle J_{\mathrm{SC}}^{i}\rangle^{(2)}
&= \sigma_{2}^{i;jk}(0;\omega,-\omega)
   E^{j}(\omega)E^{k}(-\omega),\\
\langle J_{\mathrm{IC}}^{i}\rangle^{(2)}
&= \tau\eta_{2}^{i;jk}(0;\omega,-\omega)
   E^{j}(\omega)E^{k}(-\omega).
\end{align*}
Here, $E^j$ and $E^k$ denote the optical electric-field components
along the $j$ and $k$ directions, respectively, and $i$ specifies
the direction of the induced current. $\tau$ is the carrier relaxation time, with a reference value of $1~\mathrm{fs}$.
For two-dimensional systems, the calculated nonlinear photocurrent
response coefficients were rescaled by a factor of $L_z/d_x$ to
eliminate their artificial dependence on the vacuum spacing, where
$L_z$ is the out-of-plane lattice parameter and $d_x$ is the
effective physical thickness of the monolayer at composition $x$ ~\cite{Panday2019}.

First-principles calculations were performed using the Vienna \textit{ab initio} Simulation Package (VASP) within the projector-augmented-wave method~\cite{Kresse1996,Blochl1994,KresseJoubert1999}. The exchange-correlation potential was described by the Perdew--Burke--Ernzerhof (PBE) functional~\cite{PBE1996}, with a plane-wave energy cutoff of 500~eV. Self-consistent calculations employed a $\Gamma$-centered $12\times8\times1$ $k$-point mesh and an electronic energy convergence criterion of $10^{-6}$~eV. Isovalent Ag substitution was modeled using the virtual-crystal approximation (VCA)~\cite{Bellaiche2000}, in which each mixed Cu/Ag site was represented by a virtual atom with a composition-weighted effective potential. For Cu$_{2-x}$Ag$_x$Bi$_2$S$_4$, the Cu and Ag potential weights were set to $1-x/2$ and $x/2$, respectively, such that $x=0.4$ corresponds to 20\% Ag occupation of the metal sites. Each composition was relaxed independently, allowing the in-plane lattice vectors and Bi/S atomic coordinates to relax while keeping the fractional coordinates of the virtual metal sites fixed. The out-of-plane lattice parameter was fixed at $L_z=35.4427$~\AA{} to maintain sufficient vacuum separation between periodic images. Structural relaxation was continued until the forces on the unconstrained atoms were below $0.01$~eV\,\AA$^{-1}$. Spin--orbit coupling (SOC) was included in both structural relaxation and electronic-structure calculations for all six compositions. The phonon calculation details and the phonon dispersions for all six compositions are provided in the Supporting Information (SI), with the dispersions shown in Fig.~\textcolor{blue}{S1}.
To evaluate the nonlinear photocurrent responses, maximally localized Wannier functions were constructed using Wannier90~\cite{Marzari1997,Souza2001,Pizzi2020}. For each composition, 56 spinor Wannier functions were generated from metal-$d$, Bi-$p$, and S-$p$ orbital projections. The resulting Wannier Hamiltonians were subsequently employed to calculate the shift and circular injection currents using WannierBerri~\cite{Yates2007,Ibanez2018,Tsirkin2021}. The VASP and Wannier-interpolated bands are compared in Fig. \textcolor{blue}{S2}. Both responses were evaluated on a dense, uniform $400\times400\times1$ $k$-point mesh to achieve accurate Brillouin-zone integration. Additional computational details are provided in the SI.

\section{RESULTS}

\begin{figure}[t]
\centering
\includegraphics[width=\linewidth]{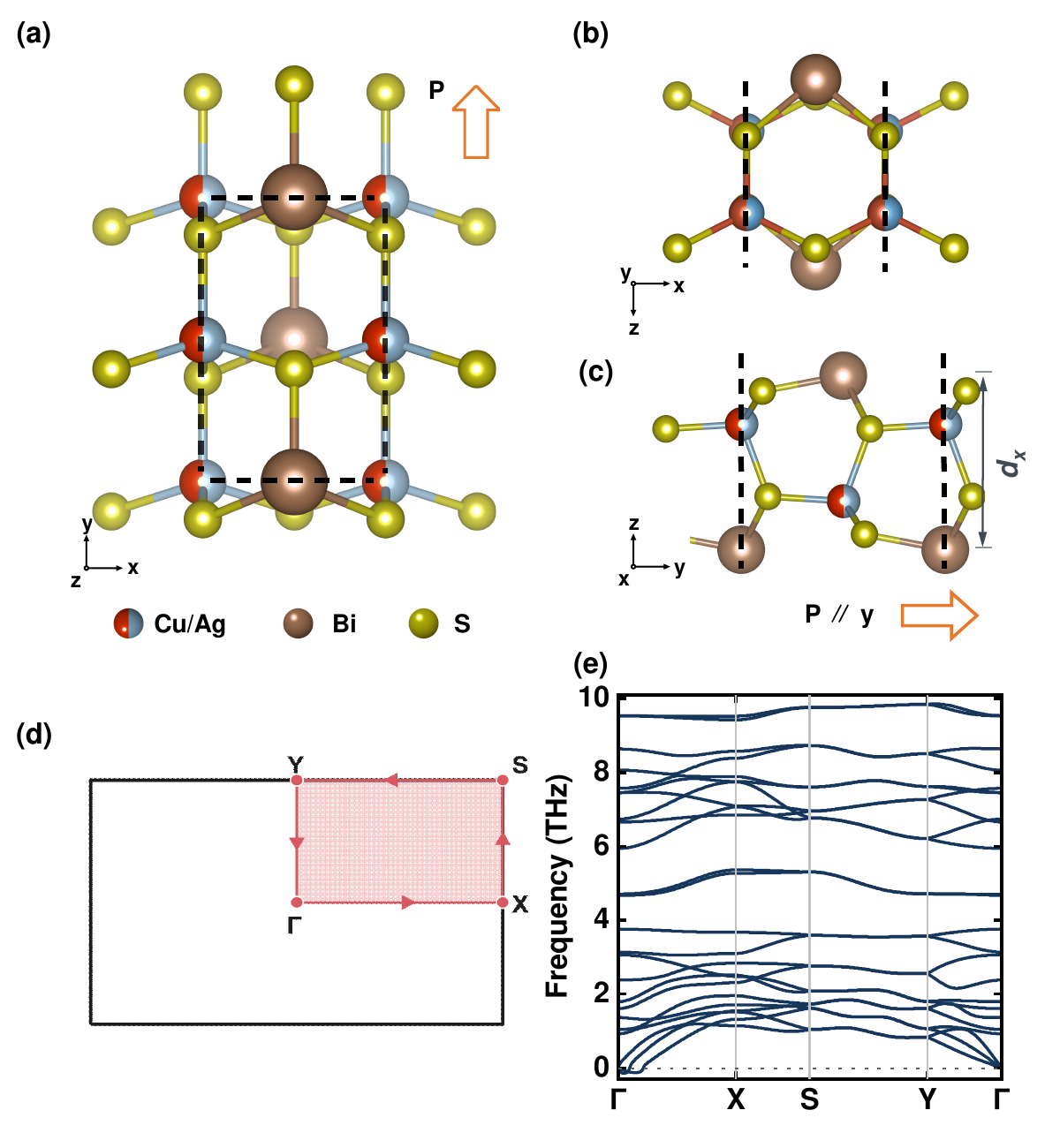}
\caption{Crystal structure and Brillouin zone of the parent monolayer.
(a) Top view and side views along (b) $y$ and (c) $x$.
Orange markers identify the polar axis parallel to $y$:
the arrows show its in-plane projections.
The thickness in (c) is the separation between the outermost atomic planes.
Bi and S are shown in copper brown and yellow, respectively.
Bicolored Cu/Ag spheres identify the metal sites where Ag substitutes for Cu.
The parent contains Cu only.
(d) Brillouin zone and high-symmetry path.
(e) Parent phonon dispersion.}
\label{fig:structure}
\end{figure}

Figure~\ref{fig:structure} presents the crystal structure and phonon dispersion of the parent Cu$_2$Bi$_2$S$_4$ monolayer \cite{Wang2021CuMCh2,Fang2022CuMN2}. As illustrated in Fig.~\ref{fig:structure}(a)–\ref{fig:structure}(c), the monolayer adopts a buckled orthorhombic structure with optimized in-plane lattice constants of $a=3.950$ Å and $b=6.217$ Å, and a thickness of approximately 5.236 Å. The parent monolayer belongs to space-group type $Pmc2_1$
with point group $mm2$ ($C_{2v}$), with the polar axis oriented along the $y$ direction, and the corresponding first Brillouin zone is plotted in Fig.~\ref{fig:structure} (d). The parent monolayer exhibits a calculated effective in-plane
polarization change of $106~\mu\mathrm{C\,cm^{-2}}$ along $y$
relative to a centrosymmetric reference structure. This magnitude
falls between the reported effective in-plane polarizations of
monolayer SnS ($80~\mu\mathrm{C\,cm^{-2}}$) and GeSe
($130~\mu\mathrm{C\,cm^{-2}}$)~\cite{Rangel2017}. The calculated phonon dispersion of the parent monolayer [Fig.~\ref{fig:structure}(e)] exhibits no pronounced imaginary-frequency branches, supporting its dynamical stability within the numerical accuracy of the calculation. These structural and symmetry characteristics establish Cu$_2$Bi$_2$S$_4$ as a suitable reference system for exploring alloying-controlled shift and injection photocurrents.

In order to further determine whether a shift current and
injection current component is symmetrically allowed in Cu$_2$Bi$_2$S$_4$ monolayer, one can perform a simple group theory analysis. The electric-field components transform as
$A_1$ ($E_y$), $B_1$ ($E_x$), and $B_2$ ($E_z$),
and the current components follow the same representations.
Thus, $\Gamma_E=\Gamma_J=A_1\oplus B_1\oplus B_2$.
The second-order electric field transforms as
$\Gamma_{EE}=\Gamma_E\otimes\Gamma_E
=3A_1\oplus2A_2\oplus2B_1\oplus2B_2$.
These nine components separate into six symmetric
and three antisymmetric components, with
$\Gamma_{EE}^{\mathrm{sym}}
=3A_1\oplus A_2\oplus B_1\oplus B_2$
and
$\Gamma_{EE}^{\mathrm{anti}}
=A_2\oplus B_1\oplus B_2$.
For shift current, the optical indices are symmetric,
and the response transforms as
$\Gamma^{\mathrm{sh}}
=\Gamma_J\otimes\Gamma_{EE}^{\mathrm{sym}}
=5A_1\oplus3A_2\oplus5B_1\oplus5B_2$.
According to Neumann's principle, the allowed terms
transform as the totally symmetric representation $A_1$.
Its multiplicity of five gives five independent
shift current components:
$\sigma^{y;xx}$, $\sigma^{y;yy}$, $\sigma^{y;zz}$,
$\sigma^{x;xy}=\sigma^{x;yx}$, and
$\sigma^{z;yz}=\sigma^{z;zy}$.
For circular injection current, the optical indices are
antisymmetric, giving
$\Gamma^{\mathrm{inj}}
=\Gamma_J\otimes\Gamma_{EE}^{\mathrm{anti}}
=2A_1\oplus3A_2\oplus2B_1\oplus2B_2$.
The two invariant terms correspond to
$\eta^{x;xy}=-\eta^{x;yx}$ and
$\eta^{z;yz}=-\eta^{z;zy}$.
For in-plane fields and currents, the independent
shift components are $\sigma^{y;xx}$,
$\sigma^{y;yy}$, and $\sigma^{x;xy}$,
while circular injection current has one independent component,
$\eta^{x;xy}=-\eta^{x;yx}$ [Fig.~S4].

Table~\ref{tab:gap-response} summarizes the evolution of the electronic band gaps and nonlinear photocurrent responses in Cu$_{2-x}$Ag$_x$Bi$_2$S$_4$ monolayers as a function of Ag concentration. As $x$ increases from 0 to 1, the indirect and minimum direct band gaps along the high-symmetry path decrease monotonically from 0.226 to 0.083~eV and from 0.248 to 0.100~eV, respectively. In contrast to this continuous band-gap narrowing, both the shift and circular injection currents exhibit nonmonotonic concentration dependence, reaching their maximum responses at $x=0.4$. Specifically, the shift current peak increases from 417.578 to 778.332~$\mu\mathrm{A}\,\mathrm{V}^{-2}$, accompanied by a redshift from 0.28 to 0.17~eV. Similarly, the injection current peak increases from 45.137 to $60.098 \times 10^9~\mathrm{A}\,\mathrm{V}^{-2}\,\mathrm{s}^{-1}$, while its peak energy shifts from 0.34 to 0.23~eV. Further Ag substitution suppresses both photocurrent responses despite the continued reduction in the band gap, with their peak energies exhibiting a slight upturn at higher concentrations [Fig.~\textcolor{blue}{S3}]. These contrasting trends demonstrate that band-gap narrowing alone cannot account for the composition-dependent photocurrent responses. Instead, the evolution of the band dispersion and associated interband transitions plays an essential role, as the shift current depends on optical transition strengths and shift-related matrix elements, whereas the circular injection current is governed by helicity-dependent optical coupling and interband group-velocity differences.

\begin{table}[t]
\centering
\small
\setlength{\tabcolsep}{4pt}
\caption{Composition-dependent band gaps and nonlinear photocurrent responses of two-dimensional Cu$_{2-x}$Ag$_x$Bi$_2$S$_4$ ($0\leq x\leq1$). $E_g^{\mathrm{path}}$ and $E_{g,\mathrm{dir}}^{\mathrm{path}}$ denote the indirect and minimum direct band gaps. $\hbar\omega_{\mathrm{sh}}$ and $\hbar\omega_{\mathrm{inj}}$ are the photon energies corresponding to the peak shift current conductivity $\sigma_{\mathrm{peak}}^{xyx}$ and circular injection current $\eta_{\mathrm{peak}}^{xxy}$, respectively.}
\label{tab:gap-response}
\begin{tabular}{ccccccc}
\toprule
$x$ & \multicolumn{2}{c}{Band gaps}
& \multicolumn{2}{c}{Shift current}
& \multicolumn{2}{c}{Injection current} \\
\cmidrule(lr){2-3}
\cmidrule(lr){4-5}
\cmidrule(lr){6-7}
& \shortstack{$E_g^{\rm path}$\\(eV)}
& \shortstack{$E_{g,\rm dir}^{\rm path}$\\(eV)}
& \shortstack{$\hbar\omega_{\rm sh}$\\(eV)}
& \shortstack{$\sigma_{\rm peak}^{xyx}$\\($\muv$)}
& \shortstack{$\hbar\omega_{\rm inj}$\\(eV)}
& \shortstack{$\eta_{\rm peak}^{xxy}$\\($\injunit$)} \\
\midrule
0   & 0.226 & 0.248 & 0.28 & 417.578 & 0.34 & 45.137 \\
0.2 & 0.167 & 0.174 & 0.21 & 612.785 & 0.27 & 55.986 \\
0.4 & 0.124 & 0.130 & 0.17 & 778.332 & 0.23 & 60.098 \\
0.6 & 0.098 & 0.110 & 0.16 & 758.792 & 0.21 & 58.986 \\
0.8 & 0.087 & 0.104 & 0.16 & 680.225 & 0.22 & 56.408 \\
1   & 0.083 & 0.100 & 0.17 & 627.326 & 0.24 & 54.938 \\
\bottomrule
\end{tabular}
\end{table}

\begin{figure*}[t]
\centering
\includegraphics[width=\textwidth]{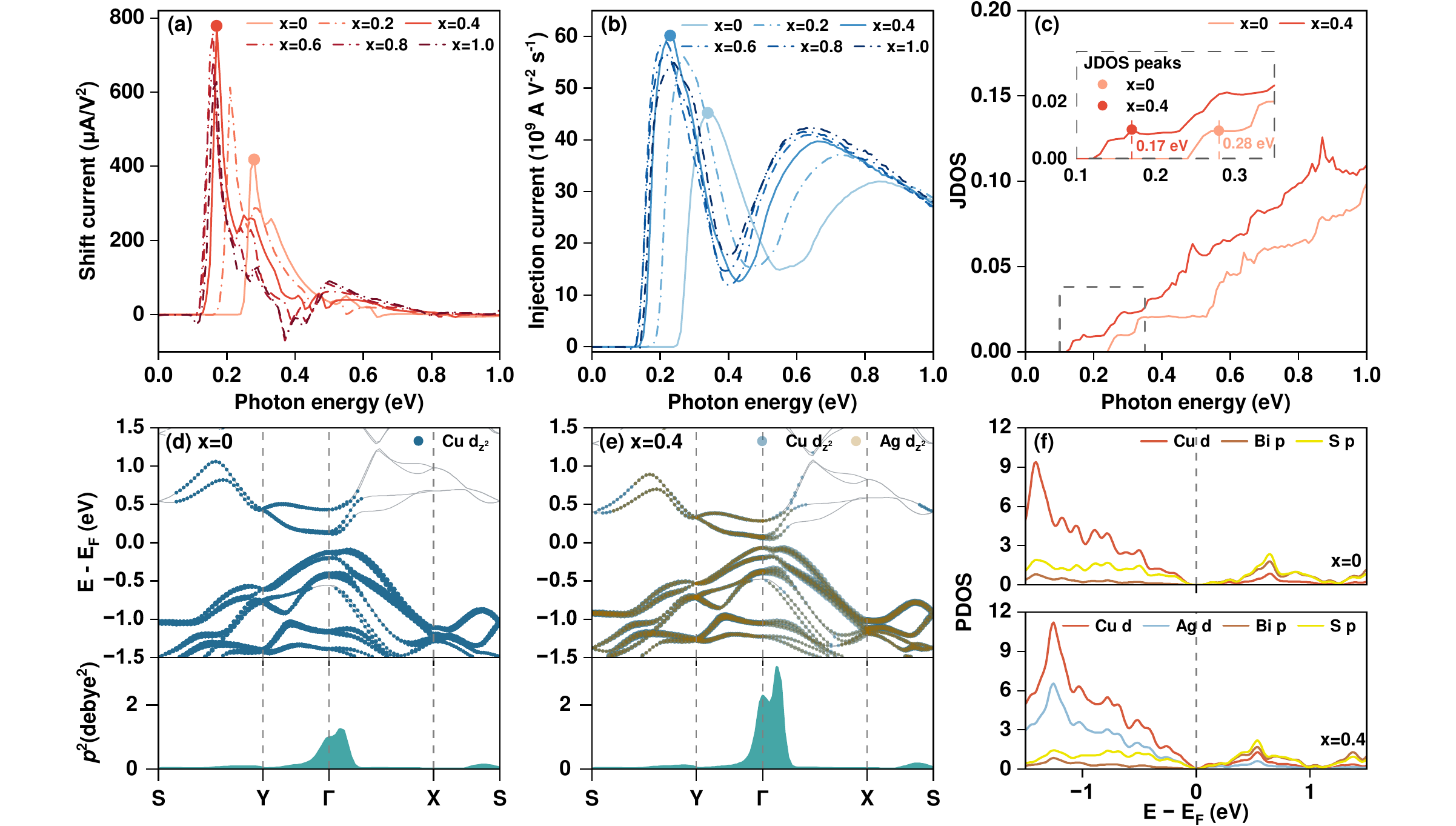}
\caption{Non-linear photocurrent spectra and electronic structure.
(a) Shift current $\sigma^{xyx}$ and (b) injection current $\eta^{xxy}$ for six compositions.
Solid curves show $x=0$ and 0.4, with circles marking their peaks.
Dash-dotted curves show the other compositions.
(c) JDOS for $x=0$ and 0.4. The dashed box marks the region enlarged
in the inset. Circles mark local JDOS maxima on a 0.01-eV energy grid,
and vertical dashed lines indicate the shift-current peak energies.
(d,e) Bands with Cu-$d_{z^2}$ and Cu/Ag-$d_{z^2}$ projections
for $x=0$ and 0.4; marker sizes indicate orbital weights.
The lower panels show the summed in-plane transition dipole strength
between the two highest valence and two lowest conduction bands.
(f) Cu-$d$, Bi-$p$, and S-$p$ PDOS for $x=0$ (upper),
with the Ag-$d$ contribution also shown for $x=0.4$ (lower).}
\label{fig:shift-spectrum}
\end{figure*}

\begin{figure*}[t]
\centering
\includegraphics[width=\textwidth]{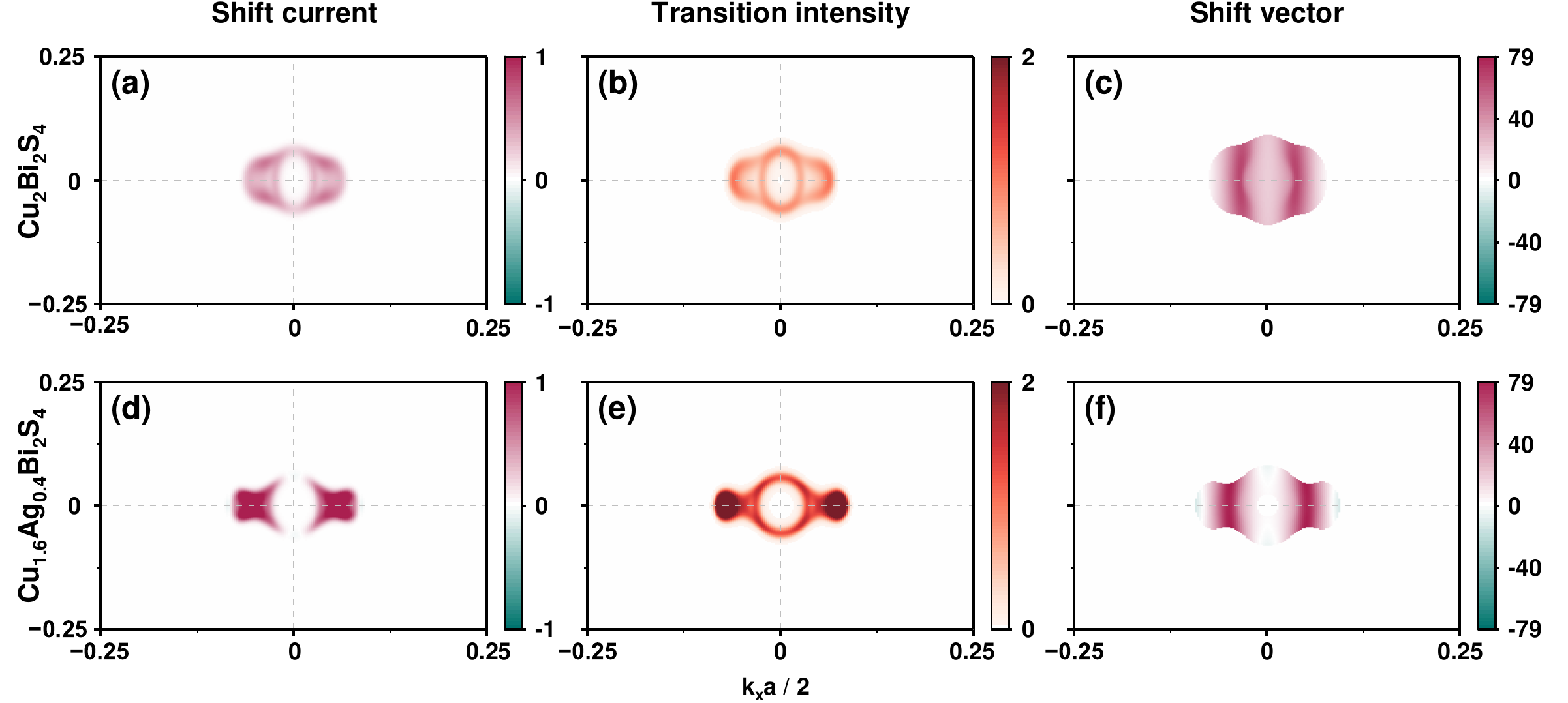}
\caption{Momentum-resolved shift current $\sigma^{xyx}$ for $x=0$ at $\hbar\omega=$ 0.28~eV
(a--c) and $x=0.4$ at $\hbar\omega=$0.17~eV (d--f).
Columns show the local shift contribution, optical weight,
and effective shift displacement.
}
\label{fig:shift-k}
\end{figure*}

To further elucidate the origin of these nonmonotonic photocurrent responses, we examine the evolution of the optical spectra and the underlying electronic structures, as presented in Fig.~\ref{fig:shift-spectrum}. Fig.\ref{fig:shift-spectrum} (a) and (b) show the composition-dependent shift current $\sigma^{xyx}$ and injection current $\eta^{xxy}$, respectively [Figs.~S5 and S6]. Both responses exhibit pronounced spectral redshifts upon Ag substitution, consistent with the progressive narrowing of the electronic band gap.
The peak shift current reaches $778.3~\muv$,
exceeding the reported in-plane peak of
$284~\muv$ in monolayer SnTe~\cite{SnTe2024}.
The peak circular injection current is
$6.01\times10^{10}~\mathrm{A\,V^{-2}\,s^{-1}}$, within the
range of $10^{10}$--$10^{11}~\mathrm{A\,V^{-2}\,s^{-1}}$
reported for group-IV monochalcogenide
monolayers~\cite{Panday2019}. To clarify whether the enhanced response primarily originates from an increased number of available optical transitions, we compare the joint density of states (JDOS) of the pristine and $x=0.4$ monolayers, as shown in Fig.~\ref{fig:shift-spectrum}(c). Ag substitution significantly enhances the JDOS over a broad photon-energy range. In particular, the inset reveals that the JDOS exhibits spectral features coinciding with the shift-current peaks at 0.28 and 0.17~eV for the pristine and $x=0.4$ monolayers, respectively, highlighting the role of resonant interband transitions in the shift-current response.

Further insight into the electronic origin of the enhanced photocurrent response is provided by the orbital-projected band structures and transition dipole moments shown in Fig.~\ref{fig:shift-spectrum}(d) and (e). Ag substitution modifies the metal-$d_{z^2}$ orbital character of the band-edge states, indicating a redistribution of orbital hybridization and the associated optical transition strengths. The projected density of states [Fig.~\ref{fig:shift-spectrum}(f)] shows that Cu-$d$ orbitals dominate much of the occupied energy region in the pristine monolayer, whereas Ag-$d$ states contribute alongside Cu-$d$ states upon substitution. In contrast, the low-lying conduction states are predominantly composed of Bi-$p$ and S-$p$ orbitals [Fig.~\textcolor{blue}{S9}]. The lower panels of Fig.~\ref{fig:shift-spectrum}(d) and (e) present the in-plane transition dipole strengths summed over transitions between the two highest valence and two lowest conduction bands. For both compositions, the strongest optical transitions are concentrated near the $\Gamma$ point, with the transition intensity at $x=0.4$ approximately twice that of the pristine system. These results suggest that Ag substitution modifies the orbital character and enhances low-energy optical coupling near the Brillouin-zone center. Moreover, more pronounced JDOS features appear at higher photon energies, where the photocurrent responses are relatively weak. These observations indicate that the enhancement of nonlinear photocurrents cannot be explained solely by the increased availability of interband transitions. Instead, the enhanced responses also reflect modifications of the optical transition matrix elements and the distinct microscopic factors governing shift and injection.

To understand the microscopic mechanism for the
enhanced BPVE in Cu$_2$Bi$_2$S$_4$ monolayer system, we split the shift
current tensor into two components of the shift vector
and transition intensity. The frequency-dependent shift current tensor $\sigma$ can be expressed as~\cite{wei2026shift}:
\begin{equation}
\sigma^{i;jk}(\omega)
= e \sum_{n,m} \int d\mathbf{k}\,
I^{jk}(m,n,\mathbf{k};\omega)
R_i(m,n,\mathbf{k}),
\label{eq:shift_current}
\end{equation}

\begin{equation}
\begin{aligned}
I^{jk}(m,n,\mathbf{k};\omega)
={}& \pi \left(\frac{e}{m\hbar\omega}\right)^2
f_{nm}(\mathbf{k}) \\
&\times P_{mn}^{j} P_{nm}^{k}
\delta\left[\omega_{mn}(\mathbf{k})\pm\omega\right],
\end{aligned}
\label{eq:transition_intensity}
\end{equation}

\begin{equation}
R_i(m,n,\mathbf{k})
= \partial_{k_i}\phi_{nm}(\mathbf{k})
-\left[A_{ni}(\mathbf{k})-A_{mi}(\mathbf{k})\right],
\label{eq:shift_vector}
\end{equation}
where $I$ represents the transition intensity, and $R$ denotes
the shift vector, which characterizes the instantaneous carrier
displacement during the optical excitation. $A$ denotes the
Berry connection, and $\phi$ represents the transition dipole
moment's quantum phase. The terms $\omega_{nm}$ and $f_{nm}$
correspond to the energy difference and occupation difference
between the involved bands, respectively.

Figure~\ref{fig:shift-k} presents the momentum-resolved shift-current contributions, optical transition intensities, and effective shift vectors within one-quarter of the Brillouin zone (BZ) at the respective peak photon energies. The corresponding distributions over the full first BZ are provided in Fig.~\textcolor{blue}{S10}. For the pristine monolayer at $\hbar\omega=$ 0.28~eV [Fig.~\ref{fig:shift-k}(a)--3(c)], the shift current contribution is primarily localized around the $\Gamma$ point, exhibiting a relatively weak and broadly distributed positive response. Upon Ag substitution, the momentum-resolved response at $\hbar\omega=$ 0.17~eV becomes substantially enhanced and develops two pronounced positive hotspots on opposite sides of $\Gamma$ along the $k_x$ direction as shown in Fig.~\ref{fig:shift-k}(d). The corresponding optical transition intensities [Fig.~\ref{fig:shift-k}(b) and 3(e)] reveal that the dominant contributions arise from the same region of the Brillouin zone, with a more pronounced localization of transition weight near these hotspots for $x=0.4$. Furthermore, the effective shift-vector distributions [Fig.~\ref{fig:shift-k}(c) and 3(f)] exhibit positive contributions in the regions associated with the dominant optical transitions. These results indicate that the enhanced shift current originates from the redistribution of momentum-resolved optical transitions and their interplay with the associated shift displacements, leading to stronger positive contributions near the Brillouin-zone center.

\begin{figure*}[t]
\centering
\includegraphics[width=\textwidth]{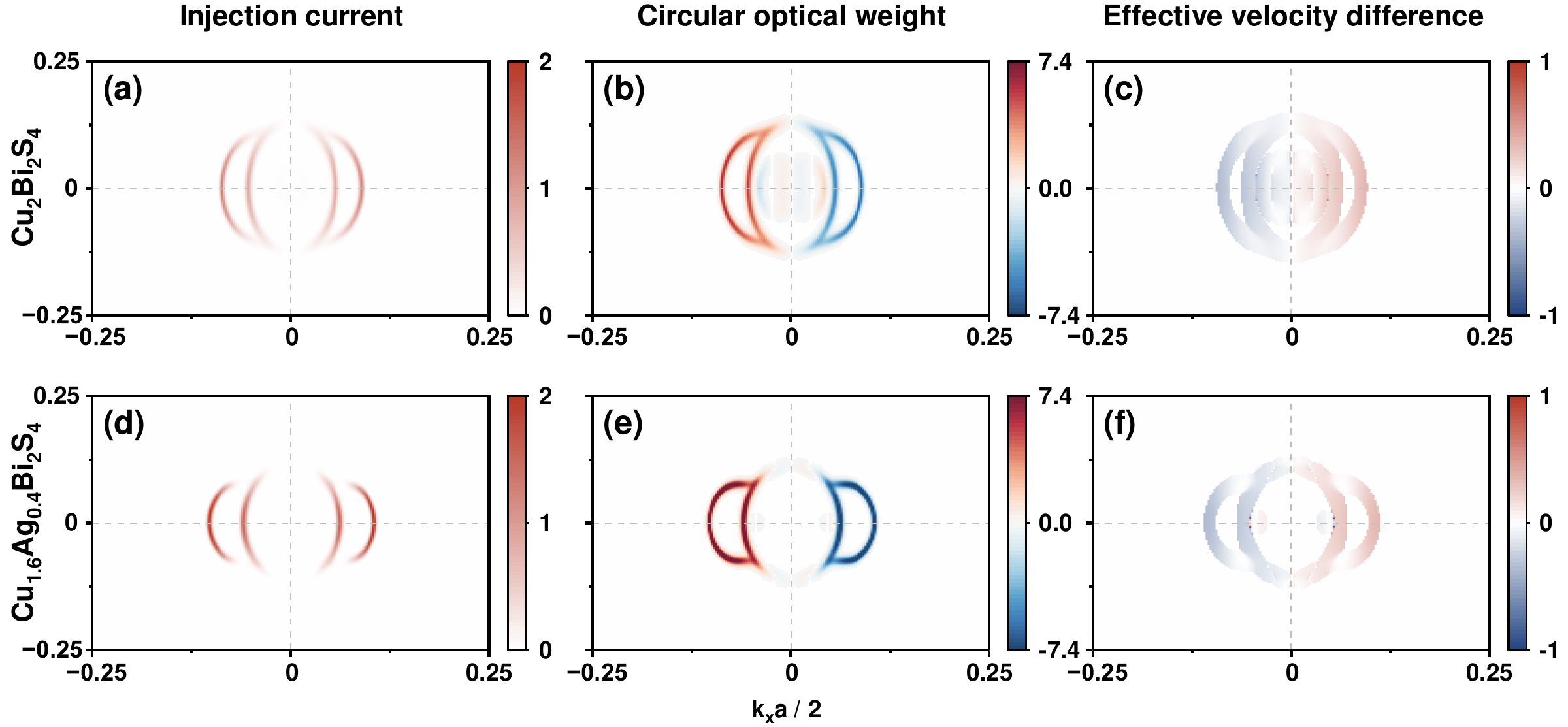}
\caption{Momentum-resolved injection current $\eta^{xxy}$ for $x=0$
at $\hbar\omega=$ 0.34~eV (a--c) and $x=0.4$ at $\hbar\omega=$ 0.23~eV (d--f).
Columns show the local injection rate, circular optical weight,
and effective velocity difference.}
\label{fig:injection-k}
\end{figure*}

Similarly, the frequency-dependent circular injection current tensor
$\eta$ can be expressed through the signed circular optical weight
and the interband group-velocity difference~\cite{de2017quantized}:
\begin{equation}
\eta^{i;jk}(\hbar\omega)=\frac{C_{\mathrm{inj}}}{N_k}
\sum_{\kb}\sum_{m\ne n}
U_{mn}^{jk}(\kb;\omega)\,\Delta v_{mn}^{i}(\kb).
\label{eq:injection-factorization}
\end{equation}
Here, $N_k$ is the number of sampled momenta.
The prefactor is $C_{\mathrm{inj}}=-\pi e^3/(\hbar V)$ in SI units,
with $e>0$ and normalization volume $V=A_xd_x$.

The signed circular optical weight is
\begin{equation}
\begin{aligned}
U_{mn}^{jk}(\kb;\omega)
={}&\bigl[f_n(\kb)-f_m(\kb)\bigr]\,
g_\gamma\!\left[\epsilon_m(\kb)-\epsilon_n(\kb)-\hbar\omega\right]\\
&\times\operatorname{Im}\!\left[r_{mn}^{j}(\kb)r_{nm}^{k}(\kb)\right],
\end{aligned}
\label{eq:injection-optical-weight}
\end{equation}
where $f_n$ is the occupation of band $n$, $g_\gamma$ is the
normalized Gaussian energy broadening, and $r_{mn}^{j}$ is an
interband position matrix element. The group-velocity difference
along $i$ is
\begin{equation}
\Delta v_{mn}^{i}(\kb)=v_{mm}^{i}(\kb)-v_{nn}^{i}(\kb),
\label{eq:injection-velocity-difference}
\end{equation}
where $v_{nn}^{i}$ is the group velocity of band $n$ along $i$.


To elucidate the microscopic origin of the enhanced circular injection current, we further examine the momentum-resolved injection current contributions, circular optical weights, and effective velocity differences at the respective peak photon energies, as shown in Fig.~\ref{fig:injection-k} (The full first BZ are provided in Fig.~\textcolor{blue}{S11}). For the pristine monolayer at $\hbar\omega=$ 0.34~eV [Fig.~\ref{fig:injection-k}(a)--4(c)], the injection current response is predominantly distributed around the $\Gamma$ point, forming two positive arc-shaped regions on opposite sides along the $k_x$ direction. Upon Ag substitution, the corresponding response at $\hbar\omega=$ 0.23~eV becomes more pronounced, with enhanced positive contributions emerging in the same regions of the BZ [Fig.~\ref{fig:injection-k}(d)]. The circular optical weights [Fig.~\ref{fig:injection-k}(b) and 4(e)] exhibit opposite signs on the two sides of $\Gamma$, reflecting the momentum-dependent asymmetry of helicity-sensitive interband optical transitions. Similarly, the effective velocity differences [Fig.~\ref{fig:injection-k}(c) and 4(f)] display an antisymmetric distribution, with signs opposite to those of the corresponding circular optical weights. These results indicate that the enhanced circular injection current arises from the interplay between helicity-dependent optical transitions and interband velocity differences, resulting in stronger positive momentum-resolved contributions upon Ag substitution. Notably, both the shift and circular injection currents are dominated by contributions near the $\Gamma$ point, consistent with the concentration of strong optical transitions in the same region, as revealed by the transition dipole strengths in Fig.~\ref{fig:shift-spectrum}(d,e).

\section{Conclusion}

In summary, we have systematically investigated the effects of isovalent Ag substitution on the BPVE of two-dimensional Cu$_{2-x}$Ag$_x$Bi$_2$S$_4$ using first-principles calculations. Ag substitution induces pronounced spectral redshifts and enhances both shift and circular injection currents, with maximum enhancements of 86.4\% and 33.1\%, respectively, at $x=0.4$. Notably, both responses exhibit nonmonotonic concentration dependence despite the continuous narrowing of the electronic band gap, indicating that band gap reduction alone does not determine the photocurrent enhancement. Electronic structure and optical transition analyses reveal that Ag substitution redistributes the orbital character and strengthens low-energy optical coupling near the BZ center. Momentum-resolved calculations further elucidate the distinct microscopic mechanisms underlying the two responses. The shift current enhancement is associated with stronger positive contributions arising from the interplay between optical transition strengths and effective shift displacements, whereas the injection current enhancement reflects the combined effects of helicity-dependent optical coupling and interband velocity differences. These findings demonstrate that nonlinear photocurrent engineering requires consideration of not only the availability of interband transitions but also their distinct microscopic characteristics, providing insights into the design of two-dimensional materials with enhanced nonlinear optoelectronic responses.
\begin{acknowledgments}
The authors gratefully acknowledge the NHR Center NHR4CES at TU Darmstadt and the High-Performance Computing Center of Jilin University for providing computational resources on the Lichtenberg high-performance computer and local HPC facilities, respectively. Xixiang Zhang, Shengqiao Wang, and Chen Shen acknowledge support from the National Key Research and Development Program of China (Grant No.~2022YFA1402501). Fu Li acknowledges support from the China Scholarship Council. Hongbin Zhang acknowledge financial support from the Deutsche Forschungsgemeinschaft (DFG, German Research Foundation) through Collaborative Research Center (CRC) 1487, ``Iron, upgraded!'' (Project No.~443703006).
\end{acknowledgments}

\makeatletter
\immediate\write\@auxout{\string\citation{apsrev42Control}}
\makeatother
\bibliographystyle{apsrev4-2}
\bibliography{references}
\end{document}